\documentclass[twocolumn]{aastex631}
\usepackage{amsmath}
\usepackage{xcolor}

\begin{document}

\title{Mass Modeling of MaNGA-Selected Dwarf Galaxies}
\author[0009-0008-2985-0726]{ChengZhang Jiang}
\affiliation{Department of Physics and Astronomy, University of California, Riverside, Riverside CA 92521, USA}
\author[0000-0003-4693-6157]{Gabriela Canalizo}
\affiliation{Department of Physics and Astronomy, University of California, Riverside, Riverside CA 92521, USA}
\author[0000-0002-8421-8597]{Hai-Bo Yu}
\affiliation{Center for Experimental Cosmology \& Instrumentation, Department of Physics and Astronomy, University of California, Riverside, Riverside CA 92521, USA}

\correspondingauthor{Chengzhang Jiang}
\email{cjian079@ucr.edu}

\begin{abstract}
Dark matter is an essential building block driving the evolution of the universe, yet its nature remains elusive. Circular velocity curves provides excellent probes to the underlying dark matter distribution, especially for dwarf galaxies, which tend to be dark-matter-dominated. We present a sample of 216 MaNGA-selected rotating bulgeless dwarf galaxies ($M_{*}\le10^{9.8}M_{\odot}$), including 19 hosting active black holes, to investigate the dark matter density profile using uniformly reduced H$\alpha$ circular velocity curves. We test various dark matter models, namely contracted cold dark matter (CDM), CDM with baryonic feedback (DC14), and self-interacting dark matter (SIDM). The contracted CDM model yields a worse fit compared to the DC14 and the SIDM models, which perform comparably. However, the DC14 model requires concentrations systemically larger than predicted by the cosmological median concentration--mass relation with some galaxies deviating by more than 3$\sigma$, while the SIDM model follows the relation closely. We rule out large-scale environment as the origin of these elevated DC14 concentrations. The inferred inner slope of the dark matter density profile is systematically steeper than predicted from hydrodynamic simulations, indicating that simulated feedback prescriptions fail to produce cusps as pronounced as observed. No obvious difference in halo mass or concentration is found between galaxies with and without active black holes, though the former host halos show a narrower range of inner density slopes. We conclude that the SIDM model best explains the observed circular velocity profiles for this sample, and that more work is needed to understand feedback processes in shaping the observed dark matter distribution, particularly the role of active black holes. \footnote{Data products are publicly available at \url{https://github.com/sugar-joh/MaNGA-Selected-Dwarf-Galaxies}}

\end{abstract}

\keywords{}

\section{Introduction} \label{sec:intro}
The nature of dark matter is one of the most pressing questions in modern astrophysics. Cold dark matter (CDM) has become the prevailing paradigm in many aspects of astrophysics, including explaining the imprints on the cosmic microwave background and understanding galaxy evolution and formation \citep{Planck}. However, the CDM model is not without challenges, some of which include the core-cusp problem and the diversity of circular velocity curve problem \citep[see][for a review]{Bullock2017}. Even though solutions involving baryonic processes are invoked to reconcile the observed tension with simulations to some extent \citep[see][for a recent review]{Sales2022}, some tension persists, suggesting that we need either an alternative model for dark matter or a more profound understanding of baryonic processes.

Self-interacting dark matter (SIDM) is an alternative to CDM, where dark matter particles are collisional and can scatter off themselves beyond gravity \citep{Tulin2018}. SIDM was first proposed by \citet{Carlson1992} and was revived by \citet{Spergel2000} who proposed SIDM to explain the mass deficit observed in nearby dwarf galaxies. Early studies with N-body simulations \citep[e.g.,][]{Yoshida2000, Burkert2000, Dave2001, Rocha2013, Peter2013, Vogelsberger2012, Zavala2013} and through the gravothermal fluid approach \citep[e.g.,][]{Balberg2002} confirmed that SIDM halos exhibit a flat density core rather than the cuspy density profile of their CDM counterparts \citep{Navarro1997}. In this stage, which is referred to as the core expansion phase, the size of the core gradually grows as dark matter collisions transfer energy to the dynamically cold core. The ability to form a density core helps alleviate the core-cusp problem in CDM \citep[e.g.,][]{deblok2008, Oh2015}. 

In the late stage of the gravothermal evolution of an SIDM halo, the central density increases rapidly and becomes more dense than its CDM counterpart \citep[e.g.,][]{Balberg2002,Bonaca2019, Nishikawa2020,Sameie2020,Zeng2022}, which can explain the origin of dense perturbers in multiple systems \citep[as shown in][]{Nadler2023, Zhang2025,Fischer2025,Li2025,Yu2026, Kong2026, Gilman2026,Vegetti2026, Tekverk2026, Zhang2026}. The final state of these collapsed cores is expected to be a black hole, which has been proposed as the seed of the supermassive black holes observed at high redshift \citep[e.g.,][]{Balberg2001,Pollack2015,Feng2021, Feng2025,Roberts2026,Jiang2026,Shen2026,Gu2026}. In general, SIDM predicts a greater diversity of dark matter distributions than CDM \citep[e.g.,][]{Turner2021, Correa2022,Yang2023, Nadler2025, Engelhardt2026}, as halos can be at different stages of gravothermal evolution \citep{Roberts2025,Fischer:2026ryr}.

Mass modeling via circular velocity curves is a promising way to probe dark matter distributions and potentially distinguish among dark matter models and baryonic feedback effects. Systematic tests of SIDM and CDM predictions require a large sample of galaxies with high-quality circular velocity curves. \citet{Kamada2017} analyzed the circular velocity curves of 30 spiral galaxies, which exhibit a wide diversity, using a semi-analytical SIDM halo model~\citep{Kaplinghat2016}. They showed that SIDM can explain this diversity by accounting for the scatter in the halo concentration--mass relation and the diversity of baryonic distributions. \citet{Creasey2017} also tested the SIDM interpretation of the diversity problem using controlled N-body simulations. \citet{Ren2019} further extended this analysis to more than 135 circular velocity curves from the SPARC sample of nearby spiral galaxies~\citep{Lelli2016}. Meanwhile, \cite{Katz2017} showed that the CDM halo model incorporating strong baryonic feedback as in~\citet{DiCintio2014} can also provide good fits to the SPARC galaxies. More recently, \citet{Zentner2022} showed that distinguishing between SIDM and CDM explanations based on the quality of fits to the SPARC circular velocity curves can be challenging.

To provide more extensive tests of various dark matter and baryonic feedback models, it is essential to expand the sample of galaxies with high-quality circular velocity curves. Beyond the local universe, optical tracers such as H$\alpha$ are widely used to place constraints on the central dark matter distribution within a few effective radius, even if they may not reach the maximum circular velocity at large effective radii \citep[e.g.,][]{Relatores2019}. \citet{Bouche2022} have found evidence for dwarf galaxies at $z\sim1$ with cored profiles beyond cuspy CDM profile using optical integral field spectroscopy, where dark matter models and feedback models can be tested.

In this work, we present a sample of low-redshift dwarf galaxies from the Mapping Nearby Galaxies at Apache Point Observatory survey \citep[MaNGA;][]{manga} to uniformly constrain their mass distributions and distinguish among competing dark matter theories. In Sec.~\ref{sec:data}, we apply an upper limit on stellar mass ($M_{*} \le 10^{9.8} M_{\odot}$), select extended, bulgeless, regularly rotating late-type galaxies, and identify active black holes using the spatially resolved Baldwin-Phillips-Terlevic (BPT) diagrams. We introduce a new technique to extract rotational velocities and asymmetric drift corrections from data cubes with limited spectral resolution. After discarding low-quality data, our final sample comprises 216 dwarf galaxies with and without active black holes. 

For baryon mass modeling, we construct the stellar potential from Sérsic profile fits assuming a thin disk, and adopt the same structural parameters for the gas potential with an effective radius three times larger . For the halo modeling, we will compare contracted CDM, modified CDM with baryonic feedback, and SIDM (Sec.~\ref{sec:mass modeling}). 

In Sec.~\ref{sec:result}, we will show that contracted CDM provides poorer fits, while the modified CDM and SIDM models perform comparably. However, the former requires systematically higher halo concentrations than predicted by the cosmological median concentration--mass relation, whereas the concentrations inferred from SIDM fits are well described by a log-normal distribution. 

Moreover, we will demonstrate in Sec.~\ref{sec:discussion} that the inferred inner density slopes are systematically steeper than those predicted by hydrodynamic simulations, suggesting that existing feedback prescriptions cannot produce sufficiently pronounced cusps. We will also show that galaxies with and without active black holes exhibit no clear differences in halo mass or concentration, although the latter have a narrower range of inner density slopes. Our findings will motivate further investigations into the roles of fundamental dark matter interactions and baryonic feedback in shaping galaxy formation.

\section{Data and Sample selection} \label{sec:data}
The MaNGA survey, a key project within the fourth generation of the Sloan Digital Sky Survey (SDSS-IV), observed over 10,000 galaxies at $z<0.15$, selected from the NASA Sloan Atlas (version v1\_0\_1) with improved sky background subtraction \citep{Blanton2011}. Observations were conducted using Integral Field Units, providing high-quality data for modeling galactic kinematics.

The primary aim of this study is to probe the underlying dark matter distribution in dwarf galaxies with or without active (central) black holes using circular velocity curves. To effectively constrain the properties of the dark matter halo, circular velocity measurements out to several effective radii, $R_e$, are typically required. Consequently, optical emission-line circular velocity curves are preferable to stellar circular velocity curves, as the latter are often limited by a low signal-to-noise ratio (S/N) in the outer regions. Additionally, the collisionless nature of stellar populations implies that such systems suffer from the well-known mass-anisotropy degeneracy \citep{Evans2009}, although anisotropic Jeans model methods has been proposed to model the stellar kinematics \citep[e.g.,][]{Cappellari2008, Richardson2013}. Therefore, we limit our sample to late-type galaxies with a relatively abundant gas supply. Because gas can cool and typically settles into a thin, rotationally supported disk, it serves as a clean tracer of the underlying gravitational potential. For these reasons, our study focuses primarily on rotationally supported late-type dwarf galaxies, a subset of which harbor active (central) black holes. Detailed selection constraints are provided in the subsequent sections.
 
\subsection{Stellar Mass} \label{sec:stellar mass}
We selected galaxies with the stellar mass $M_{*} \le 10^{9.8} M_{\odot}$. Our choice of stellar mass upper limit is similar to that used in the literature targeting dwarf galaxies \citep[$\sim10^{9.5} M_{\odot}$,][]{Reines2013, Secrest2020}, ensuring an adequate size of the sample for statistical study. 

Stellar mass measurements from three different methods can be found in the literature. \citet{Blanton2007} obtained the integrated stellar mass by fitting a basis of stellar population synthesis models to photometric data \citep{Bruzual2003}. To ensure the reliability, we required that the mass derived from Petrosian aperture photometry and that derived from Sérsic photometry differ by less than 0.6 dex. Second, \citet{Sanchez2022} performed similar modeling on a spaxel-to-spaxel basis but using templates based on the MaStar stellar library \citep{Yan2019}. The total stellar mass is derived by integrating over all spaxels. Finally, \citet{Pace2019} utilized Principal Component Analysis to model the stellar mass also on a spaxel-by-spaxel basis, and the total stellar mass is then summed. We combined their independent measurements by adopting the mean value as our fiducial stellar mass. The standard deviation of these measurements serves as the uncertainty of the stellar mass.

\subsection{Morphology}
Late-type galaxies were selected based on morphology using the Deep Learning Morphology Value Added Catalogs (MDLM-VAC) provided by \citet{Sanchez2022}. Following their recommendations, our selection criteria required: (1) $P_\mathrm{LTG}\ >0.5$, (2) T-Type$\ > 0$, (3) VC$\ =3$, and (4) VF$\ =0$, where $P_\mathrm{LTG}$ is the probability of being late-type galaxy rather than early-type galaxy, T-Type is a numerical morphological classifier, VC is visual classification and VF is visual classification flag. These criteria predominantly exclude mergers. To facilitate mass modeling, we utilized the PyMorph Photometric Value Added Catalog \citep[MPP-VAC;][]{Fischer2019}, which provides photometric parameters derived from fits (Sérsic and Sérsic + Exponential) to 2D surface brightness profiles. This catalog compares two models: a single-component Sérsic profile and a two-component model consisting of an exponential disk and a Sérsic bulge. We required the FLAG\_FIT keyword = 1, indicating that a single component Sérsic profile is preferred and no significant bulge component is detected in r band for the following reason. 

Bulges typically exhibit higher mass-to-light ratios than disks due to their older stellar populations \citep{Lelli2016, Schombert2014}. Consequently, assuming that the bulge and disk share identical mass-to-light ratio could introduce systematic errors. Secondary effects such as geometric differences between the bulge and disk can lead to a $\sim20\%$ variance in the calculated circular velocity. Therefore, additional parameters are required to independently model the contribution from the disk and bulge components. As discussed in the subsequent section, the limited number of data points on our circular velocity curves precludes such independent modeling. 

We further required the r-band effective radius to be at least 3.5 arcsec, corresponding to $\sim$2.5 times the beam size (median FWHM of $\sim 1.4$ arcsec in r-band SDSS imaging). As found in \citet{Kimbrell2023}, most dwarf galaxies in their sample required an unresolved central component when observed with a space telescope at higher spatial resolution, which likely represents an active galactic nucleus (AGN) or a nuclear star cluster. A galaxy whose effective radius is comparable to the beam size would have significantly biased its morphological parameters and therefore a biased mass distribution. This cut alleviates such bias introduced by the unresolved central source.

\subsection{Regular Rotation}
The next step is to select galaxies with regular rotation. We first excluded galaxies with potential outflow detection by \citet{Rodriguez2025}. For the remaining galaxies, the velocity maps were fitted with \texttt{kinemetry} \citep{Krajnovic2006}. For a galaxy with pure rotation around the center, the observed line-of-sight (LOS) velocity at a fixed radius satisfies a simple cosine law. \texttt{kinemetry} decomposes the velocity profile at a fixed radius through Fourier expansion. The first odd harmonic coefficient $k_1$ represents the rotational velocity amplitude, while the higher-order harmonics, $k_{n}$ ($n>1$), capture velocity asymmetries. We ignored ordered radial motion which is also encapsulated by $k_1$. Following \citet{Krajnovic2011}, we defined $\overline{k_5/k_1}$ as the median $k_5/k_1$ within the effective radius excluding rings where \texttt{kinemetry} fails to find a good fit and selected only galaxies with $\overline{k_5/k_1} <0.04$. This threshold effectively rejects systems in disequilibrium exhibiting significant non-circular motion, where the circular velocity no longer traces the enclosed mass \citep{Dado2026}.

\subsection{Active Black Hole}
The final step in our selection process is to distinguish dwarf galaxies hosting active black holes. We utilized three spatially resolved BPT diagrams—specifically [N\,\textsc{ii}], [S\,\textsc{ii}], and [O\,\textsc{i}]—to identify AGN signatures on a spaxel-by-spaxel basis, following the methodology of \citet{Mezcua2024}. We performed the BPT diagnostics on a spaxel only if the S/N of all four required lines reaches 3.

For the [S\,\textsc{ii}] and [O\,\textsc{i}] BPT diagnostics, we employed the theoretical demarcation lines from \citet{Kewley2001} to distinguish AGN-dominated regions from star-forming regions. For the [N\,\textsc{ii}] BPT diagram, the standard Kewley line \citep{Kewley2001} may not be the most effective criterion for dwarf galaxies, despite its widespread use in more massive systems. As shown by \citet{Megdha2022}, a significant fraction of dwarf galaxies hosting active black holes fall within the composite region between the Kewley and Kauffmann lines \citep{Kauffmann2003}, indicating a combined contribution from the AGN and star formation. In extreme cases, diagnostic ratios can even fall below the Kauffmann line, where AGN signatures are only detectable at other wavelengths \citep[e.g.,][]{Aravindan2024}. Consequently, we adopted the more conservative Kauffmann line to identify potential active black hole contributions in the [N\,\textsc{ii}] BPT diagram.

Additionally, we utilized the H$\alpha$ equivalent width (EW$_\mathrm{H\alpha}$) and the [N\,\textsc{ii}]/H$\alpha$ line ratio (WHAN) diagram proposed by \citet{CidFernandes2011} to further isolate active black hole signal by requiring EW$_\mathrm{H\alpha} > 3\mathrm{\AA}$ and log([N\,\textsc{ii}]/H$\alpha$)$>-0.4$. The WHAN diagram effectively eliminates contamination from e.g., diffuse ionized gas which mimics the AGN line ratio due to the dominance of low ionization emission lines \citep{Zhang2017}. 

To summarize, a spaxel is classified as containing signals from an active black hole if (1) the line ratios fall within the `AGN' region in at least one of the three BPT diagrams and (2) the line ratios satisfy the classification of `AGN' within the WHAN diagram. If a galaxy has more than 5 spaxels and more than 5\% of its spaxels classified as `AGN', it is marked as hosting an active black hole.\\ 

\subsection{Circular Velocity Measurement}
We used $^\mathrm{3D}$Barolo \citep{DiTeodoro2015} to first derive the rotational velocity from H$\alpha$, the brightest emission line in our datacube. Assuming that the gas is in dynamical equilibrium, the circular velocity ($V_\mathrm{circ}=\sqrt{R\frac{\partial \Phi}{\partial R}}$) can be expressed through the following relation:
\begin{equation}
    V_\mathrm{circ}^2 = V_\mathrm{rot}^2 + V_\mathrm{asym}^2,
\end{equation}
where $V_\mathrm{rot}$ is the rotational velocity and $V_\mathrm{asym}$ represents the asymmetric drift arising from pressure support. The rotational velocity is directly related to the observed LOS velocity $V_\mathrm{los}$ following
\begin{equation}
V_\mathrm{los}(r) = V_\mathrm{sys} + V_\mathrm{rot}(r)~\mathrm{sin}(i)~\mathrm{cos}(\phi-\phi_0),
\end{equation}
where $V_\mathrm{sys}$ is the systemic velocity of the host galaxy, $i$ is the inclination, $\phi_0$ is the position angle of the kinematic major axis on the receding side, and $\phi$ is the local position angle. 

Through a forward-modeling approach, the code generates a synthetic data cube by convolving the intrinsic velocity field with the instrumental Point Spread Function (PSF). Such method has the advantage of accounting for the beam smearing effect internally which is a severe problem for MaNGA observations due to the large beam (Full Width at Half Maximum, FWHM $\sim2.5$ arcsec). Failure to correct for beam smearing would flatten the inner slope of the circular velocity curve, thereby underestimating the enclosed mass. A caveat of the tilted-ring method used in $^{3\text{D}}$Barolo is the underlying assumption of a razor-thin disk, implying that gas kinematics at different radii are not coupled to neighboring rings. We maintained this razor-thin disk assumption throughout the mass modeling described in Section~\ref{sec:mass modeling}.

Through extensive testing, we concluded that feeding the MaNGA datacube product directly to $^{3\text{D}}$Barolo is not suitable for two major reasons. First, MaNGA spectra exhibit a wavelength-dependent line spread function with spectral resolution of $\sim 70$~km~s$^{-1}$. This resolution is a few times larger than the intrinsic emission line velocity dispersion of dwarf galaxies in our sample, which is typically $\sim 20$~km~s$^{-1}$ \citep{Law2021}. While $^{3\text{D}}$Barolo allows for modeling instrumental broadening, its ability to accurately recover such sub-resolution velocity dispersions remains a subject of investigation.

Second, the H$\alpha$ emission line profile is contaminated by the host galaxy continuum where H$\alpha$ absorption can be non-negligible. Such absorption features can bias the measurement of LOS velocity. Left uncorrected, these issues can lead to systematic biases in the derivation of both rotational velocity and asymmetric drift.

To address these issues, we constructed a cleaned datacube designed to preserve the zeroth, first and second moments of the original observations while minimizing the systematic errors described above. To achieve this, we leveraged the MaNGA Data Analysis Pipeline (DAP) products, which provide two-dimensional surface brightness and gas kinematic properties. Specifically, we utilize the HYB10-MILESHC-MASTARHC2 maps, where a Voronoi binning algorithm \citep{Cappellari2003} was employed to achieve a S/N $\sim10$ for the stellar continuum analysis. Following the subtraction of this stellar continuum, emission-line measurements are performed on individual spaxels.

We assumed that the emission-line profile in each spaxel follows a Gaussian distribution. The flux and velocity shift at each spaxel are fixed to the GFLUX and GVEL entries, respectively, while the intrinsic velocity dispersion is fixed to $\sigma_\mathrm{H\alpha}$ according to
\begin{equation}
\sigma_\mathrm{H\alpha} = \sqrt{\sigma_\mathrm{obs}^{2} - \sigma_\mathrm{inst}^2},
\end{equation}
where $\sigma_\mathrm{obs}$ and $\sigma_\mathrm{inst}$ are provided in the GSIGMA and INSTSIGMA extensions. The instrumental broadening correction $\sigma_\mathrm{inst}$ is improved at the pipeline level as described by \citet{Law2021}. For consistency across the sample, this reconstructed datacube is resampled to a uniform spectral resolution of 1 km~s$^{-1}$.

Throughout the fitting, we allowed the position angle, systemic redshift, and rotational velocity to vary, while keeping the inclination, central position, and radial velocity fixed to minimize the degree of freedom. We adopted the position angle derived from the 2D Sérsic fits in the NSA catalog as our initial guess. The inclination is calculated following
\begin{equation}
    \mathrm{cos}i = \sqrt{\frac{{(b/a)^{2}-q_{0}^{2}}}{1-q_{0}^{2}}},
\end{equation}
where $i$ is the inclination, $a$ and $b$ are the semi-major and semi-minor axes of the galaxy. The axis ratio $b/a$ is also obtained from the NSA 2D Sérsic fit. We adopted an intrinsic thickness of $q_0 =0.15$ following \citet{Stark2009}.

A known limitation of the modeling software is its difficulty in faithfully recovering the innermost rotational velocities when the velocity gradient is steep\footnote{Di Teodoro, E.M., private communication}. Extensive testing reveals that this issue tends to overestimate the rotational velocity within the PSF FWHM. We used the method outlined in the Appendix to resolve this issue. 

The asymmetric drift term is defined as:
\begin{equation}
    V_\mathrm{asym}^2 = -R \sigma_\mathrm{H\alpha}^2\frac{\partial\mathrm{ln}(\Sigma_{\mathrm{H}\alpha}\sigma_\mathrm{H\alpha}^2)}{\partial R}, 
\end{equation}
where $\sigma_\mathrm{H\alpha}$ is the H$\alpha$ velocity dispersion, $\Sigma_\mathrm{H\alpha}$ is the H$\alpha$ surface density \citep{Oh2015}. Due to the large beam size, the H$\alpha$ flux map can be dominated by bright \textsc{Hii} regions, preventing an accurate surface brightness measurement of the underlying disk. We therefore assumed that the H$\alpha$ surface brightness can be traced by that of the stars, following \citet{Burkert2010}. For the velocity dispersion profile, we adopted a linear relation as a function of radius, allowing the asymmetric drift correction to be calculated analytically.

\subsubsection{Uncertainty}
When generating the cleaned datacube, we introduced systematic uncertainty by fixing the line profile to a Gaussian shape, where the velocity shift and velocity dispersion are set to the best Gaussian fit. This approach ignores potential deviations from a Gaussian profile caused by beam smearing or physical processes such as outflows or inflows. Such an assumption could theoretically bias the measurement of first and second moments (velocity shift and velocity dispersion), which in turn affect the statistical uncertainty of $V_\mathrm{rot}$. We examined the uncertainty of the velocity shift from the DAP map, which includes both statistical and systematic uncertainty and is found to be $\lesssim 10$ km~s$^{-1}$. Consequently, we concluded that a 5 km~s$^{-1}$ uncertainty is sufficiently conservative to account for these systematic effects. This value is added in quadrature to the error budgets.

In the subsequent step involving the normalization curve, the associated uncertainty is defined as the Median Absolute Deviation of the 50 mock normalization curves. This uncertainty is then propagated to the final normalized rotational velocity.\\

In a final round of quality cuts, we applied four criteria to refine the sample. First, we retained only galaxies with more than three data points to constrain the three free parameters of our mass models. Following \citet{Burkert2010}, we enforced the thin-disk approximation by requiring $V_\mathrm{rot}/\sigma>3$ at the effective radius (or at the outermost measured radius if the data do not extend to the effective radius). We also required the circular velocity to remain within $1\sigma$ of the rotational velocity at all radii so that asymmetric drift remains subdominant. Moreover, we excluded galaxies whose velocity dispersion increases toward larger radii based on a linear fit, This criterion excludes systems where diffuse ionized gas decoupled from the rotating disk dominates kinematics at larger radii, while minimizing the effects of tidal interaction heating the gas and driving turbulence. 

\begin{figure}
    \centering
    \includegraphics[width=1.0\linewidth]{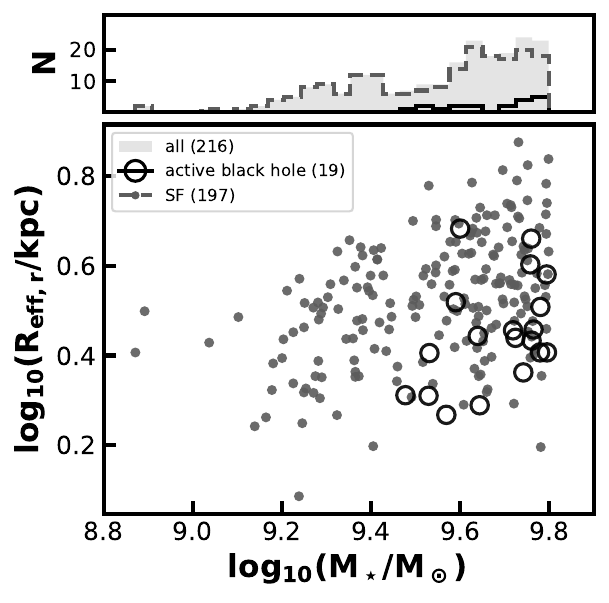}
    \caption{Galaxy stellar r-band effective radius versus mass of the final sample. The galaxies hosting active black holes are circled out. In the upper panel, the black solid line denotes the stellar mass distribution of galaxies hosting active black holes, the dark gray dashed line shows that of the SF galaxies, and the gray histogram shows the overall distribution.}
    \label{fig:mstellar distribution}
\end{figure}

This leaves us with a final sample of 216 galaxies, 19 of which contain active black holes. The size mass relation and stellar mass distribution of the final sample are shown in Fig.~\ref{fig:mstellar distribution}. The stellar mass range of galaxies hosting active black holes is notably narrow, spanning $10^{9.4} - 10^{9.8}M_\odot$, compared to that of star forming galaxies (SF galaxies, $10^{8.8} - 10^{9.8}M_\odot$), as the BPT diagram is more effective in more massive systems where the AGN contribution is stronger. The galaxy effective radii span a wide range, reflecting the diverse morphologies within our sample. Notably, galaxies hosting active black holes exhibit systematically smaller effective radii at a fixed stellar mass. This trend can be attributed to higher gas surface densities in compact galaxies, which enhance the detectability of active black holes on the BPT diagram.

\section{mass modeling} \label{sec:mass modeling}
Our primary goal is to infer dark matter distributions in the sample of galaxies. The total circular velocity can be separated into contributions from baryonic matter (stars and gas) and dark matter, following
\begin{equation}
    V_\mathrm{circ}^2 = V_\mathrm{star}^2 + V_\mathrm{gas}^2 + V_\mathrm{dm}^2,
\end{equation}
We performed Bayesian analysis using the Python package \texttt{emcee} \citep{emcee} by maximizing the posterior ln$\mathcal{L}$ given the observed circular velocity and its uncertainty:
\begin{equation}
    \ln \mathcal{L} = -0.5 \sum \left( \frac{V_{\mathrm{circ, obs}} - V_{\mathrm{circ, model}}}{\sigma_{\mathrm{circ}}} \right)^2
\end{equation}
In the following sections, we described how each component contributes to the total circular velocity.

\subsection{Stellar Disk}
Assuming that the disk is razor thin and that the mass distribution follows the r-band surface brightness, we derived the gravitational potential of the stellar disk component from the best-fit 2D Sérsic profile using \texttt{galpy} \citep{Bovy2015}. The total stellar mass is set to the fiducial value as discussed in Section~\ref{sec:data}.

\subsection{Gas Disk}
The interstellar medium of dwarf galaxies is composed of multi-phase gas, including cold atomic gas, cold molecular gas, and warm and hot ionized gas. \citet{Lelli2022} suggests that these multi-phase gas components generally contribute less than 10\% of the atomic gas mass, i.e., that of \textsc{Hi}. Therefore, we adopted the atomic gas mass, which is predominantly \textsc{Hi}, as a proxy for the total gas mass. \textsc{Hi} data are taken from the \textsc{Hi}-MaNGA program, the \textsc{Hi} follow-up observations for the SDSS-IV MaNGA survey, where the total flux and integrated \textsc{Hi} mass are measured \citep{Masters2019, Stark2021}. Due to limited spatial resolution, we assumed that the gas forms a razor-thin rotating disk that follows a similar distribution as the stellar disk but with a scale length three times larger than that of the stellar disk \citep{Karukes2017}. The total gas mass $M_\mathrm{gas}$ is fixed at 1.33 times the \textsc{Hi} mass ($M_\mathrm{HI}$) to account for the He abundance. The gravitational potential of the gas disk component is also derived using \texttt{galpy} and the integrated mass is kept fixed throughout the fitting.

\subsection{Dark Matter Profile}
We investigated CDM and SIDM for comparison. When a dark matter halo accretes baryonic matter, two different types of baryonic responses can change the halo structure: adiabatic contraction and baryonic feedback. On one hand, in the presence of baryon infall, the dark matter halo contracts, leading to a more concentrated density profile \citep{Blumenthal1986}. On the other hand, feedback operates in the opposite manner by effectively injecting energy to redistribute the halo \citep{Pontzen2012}. Due to the collisional thermalization of dark matter particles, the SIDM halo is more responsive to the presence of the baryonic potential \citep[e.g.,][]{Kaplinghat2014, Elbert2018, Sameie2018}. Motivated by simulations that the stellar masses of our sample fall within the sweet spots of these baryonic responses, we systematically compared three different CDM and SIDM models: contracted NFW, DC14, and the SIDM model.

\textbf{Contracted NFW profile} Without including the influence of baryons, a CDM halo follows a universal Navarro-Frenk-White (NFW) profile \citep{Navarro1997}:
\begin{equation} \label{eq:nfw}
    \rho_\mathrm{NFW}\left(r\right) = \frac{\rho_s}{(\frac{r}{r_s})\left[1+\frac{r}{r_s}\right]^2},
\end{equation}
where $\rho_s$ is the scale density, $r_s$ is the scale radius. We defined the virial mass $M_\mathrm{vir}$ and virial radius $r_\mathrm{vir}$ of a dark matter halo as the mass and radius within which the mean density reaches $\Delta$ times the critical density $\rho_\mathrm{crit}$, where $\Delta=200$ for the contracted NFW and SIDM halos and $\Delta=104.2$ for the DC14 halo. The concentration of the halo $c_\mathrm{vir}$ is defined as the ratio between the virial radius and the scale radius, $c_\mathrm{vir}=r_\mathrm{vir}\ /\ r_s$.

The NFW profile shown in Eq.~\ref{eq:nfw} is modified after baryonic matter condenses to the central region of the halo \citep{Blumenthal1986}. \citet{Gnedin2004} provide a semi-analytic approach to model the effects of baryon condensation. This formalism assumes that both baryons and dark matter initially follow an NFW profile, after which the baryons eventually cool and transform into stars described by a Hernquist profile \citep{Hernquist1990}. We obtained the final Hernquist profile by matching the baryonic gravitational potential to a spherical Hernquist potential. Here, we kept the stellar mass at the fiducial value while fitting the Hernquist profile. The contracted NFW profile for a given halo mass and concentration is then generated using the code by \citet{Jia2026} (see also \citet{Jiang2023} for a full description of the code), which implements this formalism.

\textbf{DC14 profile} Supernova feedback has been invoked to explain the cored dark matter profile observed in nearby dwarf galaxies \citep{Pontzen2012}. Various suites of hydrodynamic simulations have confirmed that supernovae can inject energy into the central dark matter, resulting in the formation of a dark matter core \citep[e.g.,][]{Tollet2016, Fitts2017}. \citet{DiCintio2014} show that the baryon modified dark matter profile can be described by a double power-law profile \citep{Zhao1996}:
\begin{equation}
    \rho\left(r\right) = \frac{\rho_s}{(\frac{r}{r_s})^{\gamma}\left[1+(\frac{r}{r_s})^{\alpha}\right]^{(\beta-\gamma)/\alpha}},
    \label{eq:zhao}
\end{equation}
\begin{subequations}\label{eq:dc14}
\begin{align}
    \alpha &= 2.94 - \log_{10}\!\left[ 10^{-1.08(X+2.33)} + 10^{2.29(X+2.33)} \right], \label{eq:alpha} \\
    \beta  &= 4.23 + 1.34X + 0.26X^2, \\
    \gamma &= -0.06 - \log_{10}\!\left[ 10^{-0.68(X+2.56)} + 10^{X+2.56} \right], \\
    r_{-2} &= \left( \frac{2-\gamma}{\beta-2} \right)^{1/\alpha} r_s . \label{eq:rs}
\end{align}
\end{subequations}
where $X=\log(M_{*}/M_\mathrm{vir})$ and $r_s$ is the scale radius. $r_{-2}$ is defined as the radius where the logarithmic slope of the density profile equals $-2$ ($d\ln\rho/d\ln r=-2$), and the conversion from $r_s$ follows Eq.~\ref{eq:rs}. The halo concentration from hydrodynamic simulations is defined as $c_{-2}=r_\mathrm{vir}/r_{-2}$ and can be converted to the concentration $c_\mathrm{vir}$ of the counterpart halo in dark-matter-only simulations as follows
\begin{equation}
    c_\mathrm{vir} = c_{-2} / (1+0.00001\mathrm{e}^{3.4(X+4.5)})
\end{equation}

\textbf{SIDM profile} \citet{Kaplinghat2014} proposed a semi-analytical method to model SIDM density profiles in the presence of a static baryonic potential \citep[see also][]{Kaplinghat2016, Kamada2017}. An SIDM halo can be divided into two regions set by $r_1$, where $r_1$ denotes the radius within which the average dark-matter
particle has experienced more than one scattering over the lifetime of the halo. Within the inner regions $r<r_1$, the density profile can be modeled by solutions to the isothermal Jeans equation, coupled with Poisson equation. In the out regions $r>r_1$, dark matter remains collisionless. This isothermal Jeans model has been tested and confirmed by hydrodynamical SIDM simulations \citep{Robertson2018, Robertson2021}. \citet{Jiang2023} and \citet{Jia2026} further extended this model by stitching the inner core profile to the contracted NFW outskirt to describe the full extent of the SIDM halo during both the core expansion and core collapse phases.

In this work, we used the code developed by \citet{Jia2026} to conduct SIDM fits. In order to accelerate MCMC analysis, we precalculated a grid of halo parameters — specifically halo mass and concentration — at the best-fit Hernquist profile. We assessed the interpolation error by doubling the grid sampling and found converged results. Unlike \citet{Jia2026}, we fixed the age of the SIDM halo at $t=10$ Gyr, motivated by the low redshift ($z\sim0.02$) of our galaxy sample. We also fixed the self-interaction cross-section at 10~cm$^2$~g$^{-1}$ across the sample. This is because the inherent degeneracy between concentration and cross-section prevents us from pinpointing an exact cross-section value \citep{Ren2019, Essig2019}. This choice of cross section is consistent with that adopted in \citet{Kong2025}, but larger than the value of 3~cm$^2$~g$^{-1}$ used in \citet{Kamada2017,Ren2019}. Adopting 10~cm$^2$~g$^{-1}$ ensures that halos can reach maximum core expansion or even the core-collapse phase within their lifetimes. For galaxies with sharply rising circular velocity profiles, core-collapsed solutions are favored, and a relatively large cross section can enhance the diversity of SIDM halo profiles, as demonstrated in~\cite{Roberts2026}. Noted that for a viable SIDM model, the cross section must be velocity-dependent, the constant cross section we assumed should regarded as an effective cross section \citep{Yang2022} for a given galaxy in the sample.

\begin{figure*}
    \centering
    \includegraphics[width=1.0\linewidth]{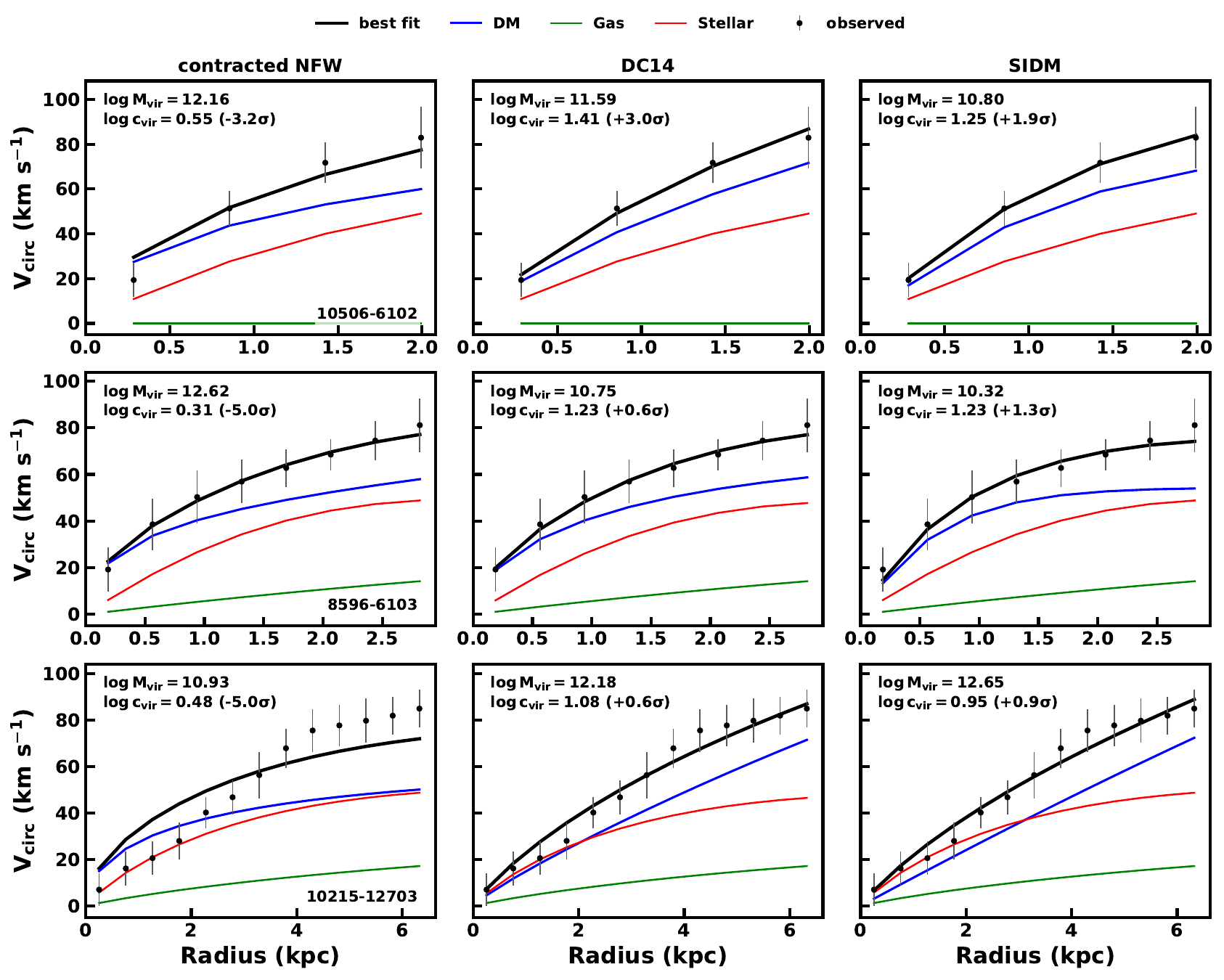}
    \caption{Circular velocity profile fits for three different models : contracted NFW (left), DC14 (middle), and SIDM (right). Each row corresponds to a different galaxy, while each column shows the same profile fit. The black solid line represents the total circular velocity with smallest $\chi^2_\nu$, the blue line represents the dark matter contribution, and the red and green lines represent the stellar and gas contributions to the circular velocity.}
    \label{fig:vcirc profile}
\end{figure*}

\textbf{Zhao profile} We additionally fit a Zhao profile \citep{Zhao1996}, the same as Eq.~\ref{eq:zhao}, but treating $\alpha, \beta$, and $\gamma$ as free parameters, unlike in the DC14 profile. We use the same definition of halo concentration as in the NFW profile. We note that this halo concentration is not well defined in the cosmological context, but serves only as a parametrization. We therefore do not compare the Zhao profile with the other models in the concentration--mass relation, and instead use it only to directly compare with the hydrodynamic simulations described in Section~\ref{sec:inner slope}. Given its six free parameters, we fit only a subset of 140 galaxies with the Zhao profile, where the number of data points exceeds the degrees of freedom.\\

For fits using the contracted NFW  and SIDM profiles, we treat the halo mass $M_\mathrm{vir}$ and the concentration $c_{vir}$ as free parameters, while fixing the stellar mass to be the fiducial value as discussed in Section~\ref{sec:stellar mass}. For the DC14 and Zhao profiles, besides $M_\mathrm{vir}$ and $c_\mathrm{vir}$, we also treat the stellar mass $M_*$ as a free parameter, but imposing a Gaussian prior on it, with the mean and standard deviation fixed to the fiducial stellar mass and its uncertainty. For all four models, we impose a flat prior on the halo mass, with a minimum of at least 5 times the baryonic mass ($M_*+M_\mathrm{gas}$) and a maximum of $\log(M_\mathrm{vir}/M_\odot)<13$. For the contracted NFW and SIDM fit, we impose a flat prior on the halo concentration within $\pm 5\sigma$ of the cosmological median concentration--mass relation from \citet{Dutton2014}, where for the DC14 profile, the concentration is mapped from hydrodynamic simulations to dark-matter-only simulations following \citet{Katz2017}. For the Zhao profile, the concentration is instead free in the range $1<c_\mathrm{vir}<100$ with shape parameters constrained by $0.5<\alpha<3$, $2<\beta<5$, and $0<\gamma<2$.

Some of the posteriors obtained from the DC14 profile fit are bimodal, a feature also observed in the analysis of SPARC data \citep{Katz2017}. This occurs because two different values of $X=\log(M_{*}/M_{\odot})$ in the Eq.~\ref{eq:alpha} can yield the same inner density slopes; furthermore, most of our circular velocity curves do not extend to $V_\mathrm{max}$, where $V_\mathrm{max}$ is the maximum circular velocity of the corresponding halo, exacerbating this degeneracy. We separate these modes using the \texttt{BayesianGaussianMixture} module from the scikit-learn package \citep{scikit-learn}, which employs Bayesian inference to determine if multiple modes are statistically preferred. We apply this clustering to each galaxy's posterior distribution, allowing a maximum of two clusters. When two modes are identified, we retain only the one with smaller halo mass; otherwise, all points are treated as a single mode. 

All the best-fit values and $1\sigma$ confidence intervals are taken as the median and the 16th–84th percentile range of the posterior chain, respectively, after discarding 20\% of the chain as burn-in.

\section{Results} 
\label{sec:result}
In Fig.~\ref{fig:vcirc profile}, we show the circular velocity profile fits for three representative galaxies to illustrate the quality of our fits. The figure demonstrates that good fits are achieved regardless of the number of data points. For the galaxies 10506-6102 and 8596-6103, all three models provide equally good fits. However, the contracted NFW fits require systematically low halo concentrations. For galaxy 10215-12703, the DC14 and SIDM fits are better than the contracted NFW fits, as this galaxy has a slowly-rising circular velocity profile and a cored halo is favored.  Note for the contracted NFW fit, a halo with a concentration $5\sigma$ below the median is not enough.

\subsection{Goodness of Fit}
\begin{figure}
    \centering
    \includegraphics[width=0.9\linewidth]{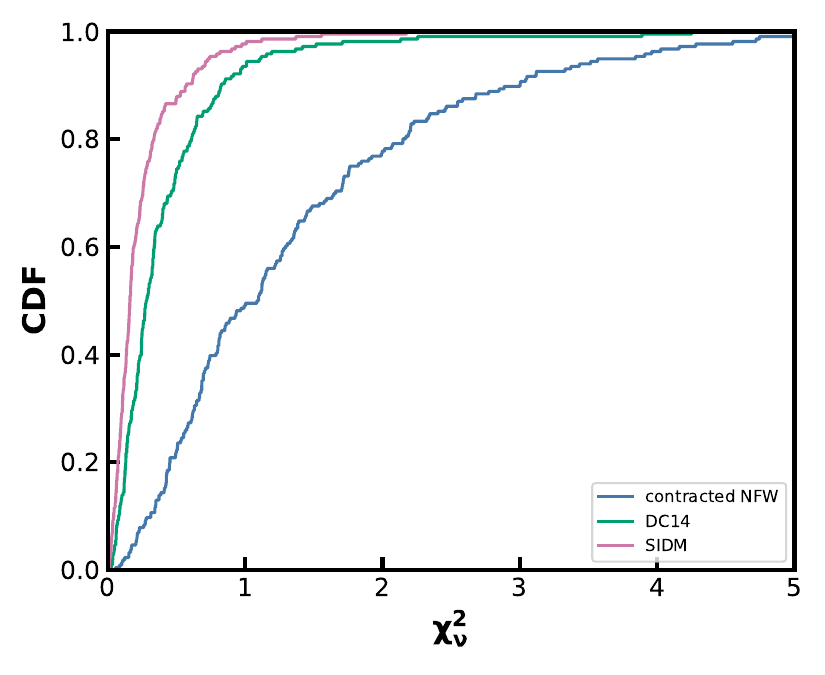}
    \caption{Cumulative distribution of $\chi^2_\nu$. The blue, green, and reddish purple line represents the contracted NFW, DC14, and SIDM profiles respectively.}
    \label{fig:reduced chi2}
\end{figure}

In Fig.~\ref{fig:reduced chi2}, we plot the cumulative distribution function (CDF) of $\chi^2_\nu$ values for the maximum posterior fits to the circular velocity curves. The median $\chi^2_\nu$ value of the SIDM fit is 0.16, compared to that of the contracted NFW at 1.10 and that of DC14 at 0.28. Taken at face value, all three models appear to provide a good fit to the observed circular velocity profile with $\chi^2_\nu \approx 1$. However, given the exceptionally small median $\chi^2_\nu$ values for DC14 and SIDM models, we suspect that the uncertainties are overestimated (mainly statistical uncertainties from $^\mathrm{3D}$Barolo). Rescaling the median $\chi^2_\nu$ values for the DC14 model to 1, the SIDM and contracted NFW models would yield values of 0.57 and 3.93, respectively, indicating that the contracted NFW model performs significantly worse than the other two. This trend implies that this sample of galaxies preferentially hosts halos with modified inner structure compared to the cuspy NFW profile. The SIDM and DC14 models perform comparably, with no statistically significant difference in $\chi^2_\nu$.

\subsection{Concentration--Mass Relation}
\begin{figure*}
    \centering
    \includegraphics[width=1.0\linewidth]{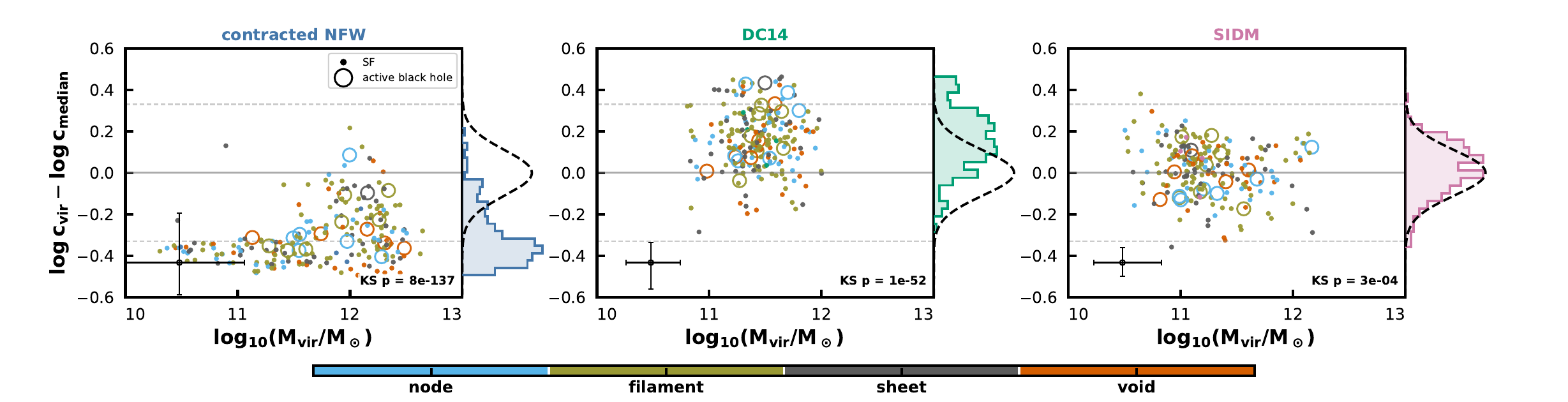}
    \caption{Halo concentration deviation from the cosmological median from \citet{Dutton2014} as a function of halo mass for three different models : contracted NFW (left), DC14 (middle), and SIDM (right). The hollow circle represents SF galaxies while the filled circle with red edges represents galaxies that hosts active black holes. The median uncertainty is plotted in the bottom left corner. The histogram shows the distribution of the halo concentration deviation from the cosmological median.}
    \label{fig:mass concentration relation}
\end{figure*}

To further compare the models, we plot the halo concentration--mass relation encapsulates the halo formation time and its accretion history. The overall halo mass inferred is comparable in both CDM and SIDM halos. However, the concentration distributions are drastically different. As shown in the left panel of Fig.~\ref{fig:mass concentration relation}, the range of concentration for the contracted CDM halo is small. However, the contracted CDM halos require systematically lower concentrations compared to the cosmological median in order to match the observed circular velocity curves. This can be understood as a result of the cuspy nature of the NFW halo. Additional effects from baryon condensation further increase the density in the innermost region. In order to prevent overestimating the total mass in the inner region, these systems generally require less concentrated halos.

Although the DC14 model yields a good fit to the sample, it is clear from the middle panel of Fig.~\ref{fig:mass concentration relation} that a wide range of concentration is required for the DC14 model to explain the diverse circular velocity curves in the sample. Taken at face value, the concentration in some of the galaxies exceeds 3$\sigma$ above the cosmological median, assuming that these are field galaxies. This suggests that although the DC14 model is known for its ability to produce cored dark matter density profiles to explain the circular velocity profiles of the SPARC sample of nearby galaxies \citep{Katz2017}, it struggles to produce to produce the halo with cuspy density profiles. We will further discuss the large concentration in the following section. 

In contrast, most of the SIDM halos lie closer to the cosmological relation, as shown in the right panel of Fig.~\ref{fig:mass concentration relation}. The SIDM model also requires a smaller range of concentrations to explain the diversity of the circular velocity curves, consistent with \citet{Roberts2025}, where strong dark matter self-interactions amplify the diversity in the density profile. There appears to be a tail in the halo mass distribution with $\log (M_\mathrm{vir}/M_\odot)\gtrsim 10^{12}$, which we attribute to poorly constrained halo masses upon inspecting the individual fits.

We further performed a Kolmogorov–Smirnov test comparing our best-fit halo concentration offsets against a normal distribution with a scatter of 0.11 dex, representing the theoretical expectation from cosmological simulations. The resulting 
p-values for both the contracted NFW and DC14 models are negligible ($<10^{-20}$), suggesting a significant deviation from cosmological simulations. On contrary, the SIDM model yields a large p-value ($3\times10^{-4}$), indicating that its concentration distribution is more statistically aligned with simulated halo populations \footnote{Here, we plot the histogram for all galaxies, including those residing in nodes. As highlighted in Section~\ref{sec:environment}, halo concentrations in the node environment can be systematically higher. Excluding these node galaxies yields even higher p-values ($10^{-3}$), bringing our sample into closer agreement with cosmological simulations.}. Notably, this agreement is achieved without fine-tuning additional parameters such as halo age or the self-interaction cross section, which remain fixed at fiducial values. This demonstrates that SIDM can reproduce diverse circular velocity curves without requiring extreme halo concentrations, alleviating concerns that SIDM fits may be inconsistent with the log-normal concentration distribution predicted by cosmological simulations, as raised by \citet{Santos2020}. For all three models, we do not observe a clear trend of halo concentration and mass dependence on whether the galaxy hosts an active black hole.


\begin{figure}
    \centering
    \includegraphics[width=1.0\linewidth]{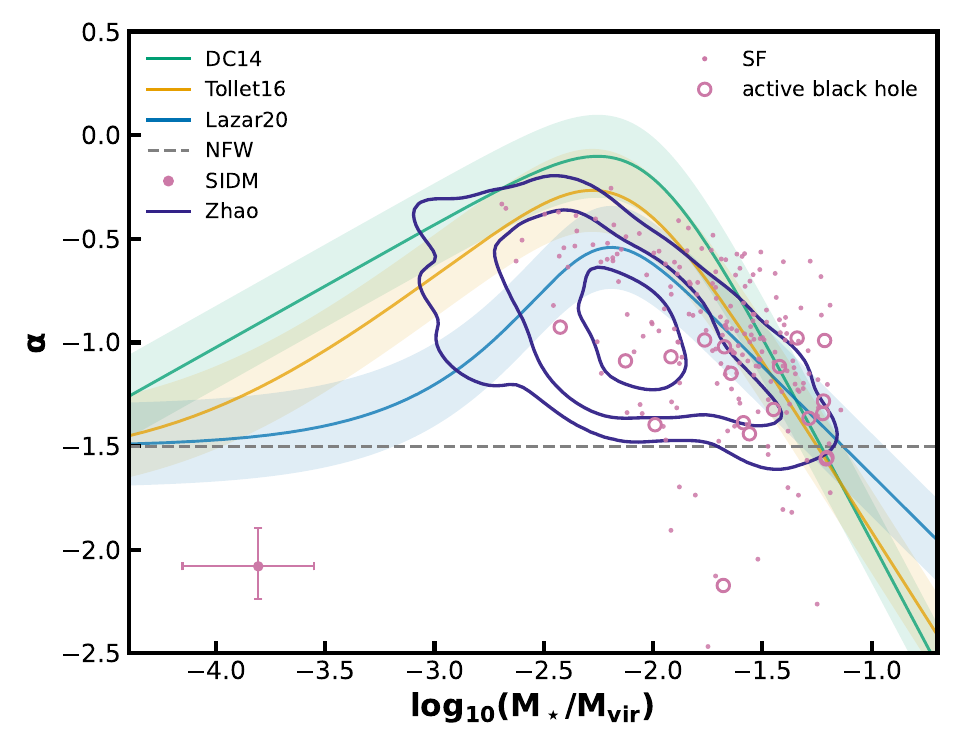}
    \caption{The inner slope $\alpha$ is defined as the logarithmic slope of the density profile between 1\% and 2\% of the virial radius, plotted against the log stellar-to-halo mass ratio. The scatter plot shows the best-fit values of the SIDM profile. Filled pink circles represent SF galaxies while hollow circles represent galaxies hosting active black holes. The median uncertainty is shown in the bottom left corner. The contours correspond to the 1, 2, and 3$\sigma$ kernel density estimates of values from the Zhao profile fits. The green, yellow, and blue lines represent the best-fit relations from three sets of hydrodynamic simulations by \citet{DiCintio2014} (NIHAO), \citet{Tollet2016} (NIHAO), and \citet{Lazar2020} (FIRE), each with different feedback prescriptions, with a constant width of 0.2 illustrating the uncertainty of the best-fit relation.  The gray dashed line shows the typical value of $\sim -1.5$ for the NFW profile.}
    \label{fig:inner slope}
\end{figure}

\subsection{Inner Slope} \label{sec:inner slope}
As we are interested in how cored the dark matter halos are, we use the inner slope $\alpha$ to quantify it, defined as 
\begin{equation}
    \alpha \equiv \frac{\log[\rho(r_2)/\rho(r_1)]}{\log(r_2/r_1)},
\end{equation}
where $r_1$ and $r_2$ are 1\% and 2\% of the virial radius, respectively, following \citet{Cooke2022}. The choice of 1\% and 2\% of the virial radius follows closely to that typically used in simulation where the density reaches convergence limit. In Fig.~\ref{fig:inner slope}, we plot the inner slope $\alpha$ as a function of the stellar-to-halo mass ratio. For the SIDM fits, most galaxies have a shallower dark matter inner slope compared to the NFW case ($\sim-1.5$), reinforcing that these galaxies preferentially reside in halos that are more cored than NFW. 

Additionally, the wide range of inner slopes showcases the diversity of the circular velocity curves, as also observed in other dwarf galaxies \citep{Oman2015}. Turning to the scatter plot in Fig.~\ref{fig:inner slope}, the inner slopes obtained from the SIDM fit span a remarkably wide range compared to the simulations, from -2.5 to -0.5. This reflects that SIDM can produce a diverse range of inner slopes, due to diverse baryonic distribution, even at fixed $M_* / M_\mathrm{vir}$, consistent with \citet{Kaplinghat2020}. 

Interestingly, within the SIDM framework, galaxies hosting active black holes appear to have a narrower range of inner slopes compared to those without, with most $\alpha$ falling between -1.5 and -1.0, though the sample size is small. This seems to suggest that AGN feedback may indirectly suppress the development of diversity in the dark matter inner slope. However, as shown in Fig.~\ref{fig:mstellar distribution}, there appears to be an observational bias in which we preferentially select compact host galaxies with active black holes. This naturally leads to higher baryonic surface densities, making their SIDM halos denser. We discuss this further in the following section.

We also found that the inner slopes obtained from the Zhao profile are systematically smaller than the predicted relations from hydrodynamic simulations with different prescriptions of stellar feedback, albeit with large uncertainties. This suggests that simulations fall short of producing halos as cuspy as observed, a phenomenon also noted in previous studies of the massive end of dwarf galaxies \citep{Relatores2019, Cooke2022}.

\subsection{Baryonic impact on the SIDM halo}

\begin{table}[]
    \centering
    \begin{tabular}{c c c}
    \hline
       Category & Baryon contracted & core collapsed \\
    \hline
    True & 148 (68.9\%) & 4 (1.9\%) \\
    False & 1 (0.5\%) & 196 (90.7\%) \\
    Ambiguous & 66 (30.6\%) & 16 (7.4\%)\\
    \hline
    \end{tabular}
    \caption{Number of SIDM halos with different baryonic impact and at different evolution stages.}
    \label{tab:sidm halo baryonic impact}
\end{table}

In this section, we discuss whether the contraction caused by baryon significantly changes the SIDM density profile. From Eq.~1 of \citet{Kaplinghat2014}, the SIDM central dark matter density scales as
\begin{equation}
\rho(0) \propto \exp(\eta), \quad \text{where } \eta \equiv \frac{\Phi_B(0)}{\sigma_0^2}
\end{equation}
quantifies the central baryonic potential $\Phi_B(0)$ relative to the SIDM velocity dispersion within the core $\sigma_0^2$ \citep{Robertson2018}. Consequently, the inner density profile remains cored for $\eta<1$ but steepens rapidly toward smaller radii for $\eta>1$. Accordingly, we classify an SIDM halo as baryon-contracted if the best fit $\eta$ lies more than $1\sigma$ above unity, and not contracted if it lies more than $1\sigma$ below. The remaining cases are categorized as ambiguous. From Table~\ref{tab:sidm halo baryonic impact}, we found that 69.5\% of the halos discussed here are baryon contracted, while there is only 1 halo that shows $\eta<1$. This suggests that SIDM halos are significantly contracted and the baryonic contraction on the SIDM halo is non-negligible at least in this range of stellar mass. This also confirms that the SIDM halos are susceptible to baryonic effects, where similar dark matter density profiles can be obtained with smaller concentration because of baryonic effects \citep{Robertson2018, Sameie2018, Despali2019, Sameie2021, Yang2026}.


We note that a large fraction of ambiguous cases come from a degeneracy in whether baryonic effects are significant. To elaborate, the data cannot distinguish between two scenarios: a low-mass halo where the baryonic matter effectively contracts the SIDM halo; or a high-mass halo that is cuspy as a result of core collapse with the aid of baryonic contraction. Both scenarios yield equally high central density to reproduce the observed circular velocity curves. This degeneracy likely arises from the fact that we only sample the rising part of the circular velocity curve. To break the degeneracy, circular velocity measurements at larger radii beyond the optical disk are required. 


\subsection{Stage of SIDM halo evolution}
The SIDM halo evolution can be generalized into two phases: core expansion and core collapse. In the first phase of evolution, the SIDM interaction thermalizes the core, causing the central density to decrease along with the expansion of the core size. When the core reaches the maximum size, the core loses energy along with increasing temperature of the core due to the negative heat capacity of gravitating system. In this stage, referred to as the core collapse phase, the central density rapidly builds up, behaving even denser in the center than its CDM counterpart. 

Here we explore which of these two phases our SIDM halos are in. For computational efficiency, we adopt the merging timescale as a proxy for the core collapse timescale, defined as the moment when the high- and low-density solutions merge \citep{Jia2026}. As shown in \citet{Jia2026}, the merging timescale follows shortly after the onset of core collapse, when the SIDM core reaches its maximum radius and the central density builds up rapidly afterwards. As shown in Table~\ref{tab:sidm halo baryonic impact}, 90.7\% of the halos are well within the core expansion phase while there are only 1.9\% of the halos in the core collapse phase given their halo age of 10 Gyr. In comparison, \citet{Jia2026} show that most SPARC galaxies can be explained with a solution in core expansion phase, the fraction of which is broadly consistent with ours.

\section{Discussion} \label{sec:discussion}

\subsection{Environmental Effect}\label{sec:environment}
In the previous section, we have shown that the DC14 model gives an overall good fit to the observed circular velocity curve. However, as shown in Fig.~\ref{fig:mass concentration relation}, the measured concentration in some galaxies would lie beyond the value inferred from dark-matter-only cosmological simulations. Additionally, in Fig.~\ref{fig:inner slope}, the inferred dark matter inner slope is systemically steeper than predicted from the hydrodynamic simulations. We try to answer the question of whether we can reconcile the observed discrepancies with environmental and baryonic effects, without invoking SIDM.

N-body simulations have shown that dark matter halo clustering depends on the halo formation time and concentration \citep[e.g.,][]{Wechsler2006}. Older halos are found to be more clustered than the universal median, highlighting that older halos are preferentially found in denser parts of the large-scale density field, known as assembly bias \citep{Croton2007}. A natural corollary of this phenomenon is that the concentration would be systematically higher in dense environments, since they were formed at an earlier epoch.

\citet{Hellwing2021} found that for halos in over dense node regions, corresponding to the densest environments in the cosmic web, the median concentration increases drastically at fixed halo mass. At the typical halo mass of our sample, the concentration generally deviates from the median by $\sim 3\sigma$. In contrast, in void, sheet, and filament environments, the halo concentration shows no significant difference from the cosmological median in the halo mass range of our sample.  We therefore test whether the galaxies in our sample indeed reside in the node environment.

We utilized the Galaxy Environment for MaNGA Value Added Catalog to characterize the large-scale structure (LSS) environment in which our galaxies reside. Specifically, \citet{Wang2016} reconstruct the large-scale structure of the universe with constrained simulations and adopt a dynamical classification method (T-web) developed by \citet{Hahn2007} and \citet{Forero2009}, which uses the eigenvalues of the tidal tensor to determine the type of local structure in the cosmic web. 

We plot the LSS classification of our galaxies in Fig.~\ref{fig:mass concentration relation}. In the DC14 model, only two galaxies that live in the node environment do correspond to large concentration. However, there is no correlation between the environment a halo lives in and its inferred concentration. This suggests that the concentration at fixed halo mass should not deviate significantly from the cosmological median. This finding disfavors environmental effects as the origin of the over-concentrated halos implied by the DC14 model \footnote{\citet{Hellwing2021} and \citet{Wang2016} employ different algorithms (NEXUS+ vs. T-web) to classify the large-scale structure (LSS) environment. While their assignments may not converge on a halo-by-halo basis, both methods rely primarily on the Hessian matrix of the local gravitational potential. Consequently, global statistics such as the halo mass function broadly agree \citep{Libeskind2018}. The primary discrepancy lies in the inability of T-web to capture thin filaments \citep{Cautun2013}, which does not affect our analysis.}. 

\subsection{Stellar Feedback}
It is widely acknowledged that supernova feedback is important in the dark matter core formation in the mass range of our sample \citep[e.g.,][]{Chan2015}. However, as is shown in Fig.~\ref{fig:inner slope}, the simulations fail to produce the cuspy density profile as observed in our sample for both galaxies with or without active black holes. 

Recent simulations have suggested that in addition to stellar mass and halo mass, star formation history also plays an important role in determining the dark matter inner slope \citep[e.g.,][]{Onorbe2015}. Late-time star formation could lead to a more cored density profile. In contrast, if early star formation builds up most of the stellar mass, a dark matter core could form temporarily but subsequent lack of stellar feedback can turn the core into a cusp because of baryon condensation. Alternatively, minor mergers can also reintroduce a cuspy density profile with the infall of a dense subhalo \citep{Laporte2015}. 

One solution may lie in tuning the stellar feedback strength to directly alter the burstiness and duration of star formation. Indeed, \citet{Cruz2026} found that with an improved feedback prescription, simulations can simultaneously reproduce both the observed mass–size relation and the diversity of circular velocity curves. We conclude that further simulations are required to understand the effects of baryonic processes and cosmological environment on the dark matter density profile, and that the DC14 profile is generally disfavored compared to the SIDM framework.

The SIDM framework adopted here assumes that the halo responds to a static baryonic potential. This approximation is justified when fitting observed circular velocity curves, as SIDM halos are expected to have largely thermalized, making the present-day baryonic distribution the relevant quantity for the fits~\citep[e.g.,][]{Robertson2018,Robertson2021}. Nevertheless, understanding the coupled dynamical evolution of SIDM halos and baryonic feedback processes remains crucial. For example, rapid gravitational potential fluctuations driven by gas outflows can delay core collapse~\citep{Kong20262}. Moreover, galaxy morphology may be strongly correlated with the cross-section~\citep{Cruz:2026wyv}. It remains to be investigated how incorporating these feedback mechanisms will affect predictions for both the mass–size relation (Fig.~\ref{fig:mstellar distribution}) and the diversity of circular velocity curves; see \cite{Kaplinghat2020} for discussion.

\subsection{AGN Feedback}
In the CDM framework, the picture is already elusive in the SF galaxies without active black holes, yet another large uncertainty is the role of active black hole feedback. Observationally, many studies \citep[e.g.,][]{Manzano-king2019, Aravindan2023} have shown that AGN feedback might also be important in the evolution of dwarf galaxies, potentially shaping the dark matter distribution. In terms of simulations, AGN feedback could affect the dark matter distribution in many ways, including direct injection of energy into the center of the dark matter halo and changes to the star formation history that thereby accelerate or postpone supernova occurrences \citep{Martizzi2012}. 

\citet{Arjona2024} find that galaxies with $M_\mathrm{BH} \gtrsim 10^6 M_{\odot}$ exhibit a cored dark matter distribution, an effect similar to supernova feedback. \citet{Arora2024} confirmed their result of dark matter suppression in the centers of dwarf galaxies. We estimate the median black hole mass in our sample using the black hole mass--stellar mass relation of \citet{Reines2015}, yielding a value of $\sim 10^6 M_\odot$. This suggests that the active black holes residing in our galaxies could have sufficient power to flatten the central dark matter profile. 

Additionally, \citet{Waterval2022} report a clear halo mass threshold of the efficiency of AGN feedback. For halo mass $M_\mathrm{halo} \gtrsim 10^{11.5}M_\odot$, the simulations with AGN feedback produces systematically smaller halo concentration than that without AGN feedback, whereas for halo mass $M_\mathrm{halo} \lesssim 10^{11.5}M_\odot$, AGN feedback has no noticeable effect. This implies that in the low-mass halo regime, the black hole lacks the power to drive the potential fluctuations that redistribute dark matter. Because most galaxies in our sample have halo masses above 
$10^{11.5}M_\odot$, they should be susceptible to AGN-driven concentration suppression and thus host extended dark matter cores, contrary to the cuspier profiles we observe.

On the other hand, \citet{Peirani2017} have shown that while AGN feedback can maintain a dark matter core by counterbalancing the fallback of gas, reduced AGN activity would lead to baryonic contraction regenerating a cuspy dark matter profile. Similarly, AGN can facilitate the cooling and condensation of gas by regulating the star formation history \citep{Koudmani2025}. In such cases, baryonic contraction can effectively increase the central dark matter density.

Within the SIDM regime, galaxies hosting active black holes exhibit a narrower range of dark matter inner slopes compared to those without, as found in Section~\ref{sec:inner slope}. It would also be worthwhile to explore in simulations how AGN feedback indirectly shapes the dark matter density profile by altering the baryonic distribution, and whether this suppresses the scatter in the dark matter inner slopes.

Taken together, while recent simulations largely neglect the role of AGN feedback in dwarf galaxies since the black holes may have insufficient power to drive feedback, mounting observational evidence suggests that active black holes may play an important role in regulating the star formation history even in low-mass galaxies. More work is required to understand the complex interplay among AGN feedback, stellar processes, and dark matter distribution for both CDM and SIDM at the low stellar mass end.

\section{Conclusion}
In this work, we presented a sample of 216 MaNGA-selected dwarf galaxies with and without active black holes. We performed uniform mass modeling using H$\alpha$ circular velocity profiles and compare three models: the contracted NFW model, the DC14 model, and the SIDM model. The SIDM and DC14 models fit the observed circular velocity profiles comparably well, while the contracted NFW model yields a worse fit. In terms of the concentration--mass relation, the DC14 model requires concentrations larger than the cosmological median, with a significant number of outliers, while the SIDM model follows it closely. Although the large-scale structure environment can bias halo concentration upward for halos residing in node environments, the outliers beyond the cosmological median show no clear preference for node environments, ruling out large-scale structure as the cause. 

The inner slope of the dark matter density profile is compared and we found a systematically cuspier density profile compared to hydrodynamic simulations. More simulations are needed to explore the effect of AGN feedback, especially in the low-mass regime, to better understand how AGN feedback directly or indirectly shapes the dark matter density profile.

Overall, the SIDM model better explains the observed circular velocity profiles in our sample. In addition, there is no clear trend in halo mass or concentration related to the presence or absence of an active black hole, although we caution that these two populations are not compared on the same footing, which we leave to future work.

\begin{acknowledgments}
This work was supported by the U.S. Department of Energy under grant No.~DE-SC0008541 and the John Templeton
Foundation under grant \#~63599 (H.-B..Y.). The opinions expressed
in this publication are those of the authors and do not
necessarily reflect the views of the funding agencies. Generative AI tools (Claude Opus 4.8–5.5 and GPT Codex 5.5–6.1) were used to assist with data reduction and analysis, as well as language editing. The scientific content and results were developed, verified, and approved by the authors.

\end{acknowledgments}

\vspace{5mm}

\software{Astropy \citep{Astropy2013, Astropy2018}, emcee \citep{emcee}, galpy \citep{Bovy2015}, $^\mathrm{3D}$Barolo \citep{DiTeodoro2015}, scikit-learn \citep{scikit-learn}
          }

\appendix
We apply a normalization correction to the innermost data point obtained from the best-fit rotational velocity with $^\mathrm{3D}$Barolo:

\begin{equation}
V_\mathrm{rot, corr}(r) = \frac{V_\mathrm{rot}(r)}{\text{norm}(r)},
\end{equation}
where $V_\mathrm{rot, corr}(r)$ is the corrected rotational velocity, $V_\mathrm{rot}(r)$ is the best-fit value, and norm($r$) represents the normalization curve. To derive this curve, we generate 50 mock datacubes using the GALMOD task in $^\mathrm{3D}$Barolo. The rotational velocity profiles adopted are generated by perturbing the rotational velocity at different radii according to their uncertainties from the initial fit. For each perturbed rotational velocity curve, we fit a spline function that passes through all but the first two data points. During the fitting, we additionally require the spline to pass through $r=0$ and $V_\mathrm{rot}=0$. This allows us to explore a wide range of possible inner circular velocity gradients while minimizing the impact of any single assumption regarding the underlying profile shape. We take the median of the 50 resulting normalization curves and apply it to our best-fit data. Our tests show that the correction primarily affects the innermost data point, while the correction to the rest of the profile is unity within uncertainty.

\bibliography{citation}{}
\bibliographystyle{aasjournal}



\end{document}